\documentclass[copyright,creativecommons]{eptcs}
\providecommand{\event}{ACL2 2026} % Name of the event you are submitting to
\usepackage{underscore}           % Only needed if you use pdflatex.

\usepackage{graphicx}
\usepackage{xcolor} 
\usepackage{amsmath}
\usepackage{amsthm}
\usepackage{amsfonts}
\usepackage{amssymb}

\usepackage{algorithm}
\usepackage{algpseudocode}
\newcommand{\NestedCall}[2]{\textproc{#1}(#2)}

\usepackage{listings}
\definecolor{commentsColor}{rgb}{0.497495, 0.497587, 0.497464}
\definecolor{keywordsColor}{rgb}{0.000000, 0.000000, 0.635294} %{1,0,0}
\definecolor{stringColor}{rgb}{0.558215, 0.000000, 0.135316}
\title{Towards Formalizing the Semantics of Lifting Argument Frames When Evaluating Remora Expressions%
\footnote{This work was partially supported by the Defense Advanced Research Projects Agency under award number
HR0011259E006. The views, opinions and/or findings expressed
are those of the authors and should not be interpreted as representing the official views or policies of the Department of Defense
or the U.S. Government. Distribution Statement ``A'' (Approved for Public Release, Distribution Unlimited).
}}
\author{Ruben Gamboa\thanks{The author would like to express his tremendous gratitude
to the Kestrel Institute for their support, and for giving the author wickedly fun projects in a fantastic environment.}
\institute{Kestrel Institute \\ Palo Alto, California \\ \& University of Wyoming  \\ Laramie, Wyoming }
\email{ruben@uwyo.edu}
}
\def\titlerunning{Remora Lifting}
\def\authorrunning{Gamboa}

\begin{document}
\maketitle

\begin{abstract}
Based on APL, Remora is a rank-polymorphic language designed to simplify the 
task of writing efficient, GPU-aware code. As such, it avoids using iteration 
(including loops and recursion) by defining a ``lifting'' mechanism that 
automatically runs a function that expects an argument of a given dimension 
over all matching parts of a higher-dimension argument. In simple cases, this 
is straightforward; e.g., calling \texttt{abs} on a vector performs an implicit 
\texttt{map}, so it returns a new vector with the absolute value of each of its 
elements. More generally, the exact mechanics of this lifting process are quite 
complicated, as they depend on all arguments to the function, which need only 
partially match in shape. In this paper, we describe a methodology that we 
follow to reason about the behavior of lifting primitive operations over compatible 
arguments.
\end{abstract}

\section{Introduction}
\label{sec:intro}

Remora is a recent modern programming language that intends to fill a very
specific niche. Based on APL, it is a rank-polymorphic language designed to 
simplify the task of writing efficient, GPU-aware code. The programmer writes
code that may benefit from parallelization, and the compiler automatically
generates code that uses the GPU to perform the computation, including planning
the data transfer between the CPU and GPU. As such, it makes some unusual design
decisions, such as avoiding the use of iteration---no loops, no 
recursion~\cite{DBLP:journals/corr/abs-1912-13451}.

In part, Remora avoids the use of iteration by supporting many of the standard
higher-order functions, such as \texttt{map}, \texttt{reduce}, and \texttt{scan}.
Another trick up Remora's sleeves is rank-polymorphism, which allows functions
to vary their behavior based on the shape of the arguments. The key
concept is that all data structures are $n$--dimensional arrays. A function
expects to receive parameters of a given rank (also known as dimension), but
it can be called with an argument of higher rank, in which case the
system automatically ``lifts'' the function to operate on the higher--ranked
arguments. I think of this is as an implicit \texttt{map} operation, where
Remora automatically uses \texttt{map} to run a scalar (rank-0) operation 
on a vector (rank-1) argument. 

The semantics of lifting is further complicated by the fact that Remora functions
allow for multiple parameters, and the actual run-time semantics differs based
on the shape of all of its arguments. For example, when you add a vector and a
matrix, the system automatically lifts the vector to a matrix by replicating it.
The result is a matrix where each row is added to the vector. As the documentation
states, learning how lifting works and figuring out how to use it to one's advantage
are the hallmark of a good Remora programmer~\cite{DBLP:journals/corr/abs-1912-13451}.

The official implementation of Remora is written in Haskell, and it is hosted
on GitHub~\cite{slepak_remora_github}. Kestrel Institute has been developing a
new implementation of Remora in ACL2. The goal of this project is to focus on
the correctness of the implementation stack, especially on any compiler
transformations that are performed to optimize the code for GPU use.
Our own focus is more modest and more traditional in scope. What we want to 
do is to reason about Remora programs, so that we can prove properties about 
them. For example, one of the reference Remora examples is an implementation
of the Darknet convolutional neural network~\cite{darknet13}. This is truly an
impressive example, but even some of the Remora maintainers admit to having
doubts about the correctness of the implementation, and they have even posed
this as a challenge to the formal methods community.

The Remora language is still under development, and the evolution
is somewhat frenetic. The reference implementation and the language
itself are still evolving, and the documentation lags quite a bit
behind. Remora is also a very complicated language, with multiple 
different types of ``function application'' for instance. This is
properly the concern of the language implementers, both at Kestrel
and Remora HQ. But as a programmer, I want to use it and reason about the
programs I write, and I want that to be easy. 

This paper takes a step in that direction. We report on recent work that
seeks to develop a general methodology for reasoning about Remora programs.
The focus of this paper is on the semantics of lifting, and we limit the
discussion to primitive operations, such as addition and multiplication.
In Sect.~\ref{sec:real-semantics}, we give an overview of the real semantics
as implemented in the Kestrel implementation. Then, in Sect.~\ref{sec:redex}, 
we present the infrastructure we have developed for reasoning about function
application in Remora. Sect.~\ref{sec:acl2-remora} describes more recent 
(``just-in-time research'') work on showing a close connection between Remora
programs and equivalent ACL2 functions. This has promise for using ACL2 as a
specification language for Remora programs, e.g., a specification for Darknet
that can be used to prove properties about the Remora showcase.

\section{The Real Semantics of Lifting}
\label{sec:real-semantics}

As mentioned above, Remora is a complicated language, involving different types
of function application---ordinary function application over values, but also 
application over the space of types, and another type of application over
indices. The molecules of Remora programs are cells, which can hold numbers,
booleans, and the like. Values, what variables\footnote{Unless they're type
variables or index variables!} in Remora programs actually 
store, are arrays of cells. 

More precisely, Remora arrays have a specific shape and rank. The rank corresponds
to the number of dimensions, e.g., a three-dimensional array requires three
indexes to access a specific cell. Additionally, a shape describes the size of
each dimension. E.g., a vector is a rank-1 data structure, so it can be indexed
with a single index. The shape tells us how many cells it has in that direction.
Thus, a 3-element vector and a 10-element vector have the same rank, but different
shape. The shape of an array is usually given as a vector of natural numbers, and
the rank is the length of that vector. For example, a 3x4 matrix has shape
[3 4] and rank 2. Scalars, the only types that can appear inside a Remora
array, are considered to be rank-0.

Rank-polymorphism in Remora applies to differences in rank, not shape. For
example, consider the addition primitive operation. In Remora syntax, which
superficially resembles Lisp, we can write \texttt{(+ 1 2)} to add two scalars. 
Unsurprisingly, the result is 3.

The same operator handles arguments of higher rank. For example, the vectors
[1 2 3] and [4 5 6] can be added element-wise to produce [5 7 9]. In this case, we
are adding two rank-1 arrays with a rank-0 operator. But the operator will not
work on arguments of different shape, as opposed to rank. For example, if you
try to add the vectors [1 2 3] and [4 5], you will get a run-time error. The
same will happen if you try to add the vector [1 2 3 4] and the matrix
[[1 2] [3 4]], even though they have the same number of cells.

The more interesting case is when the arguments have different, but compatible 
ranks. There are, of course, important limitations. What should be the result
of adding [1 2] and [[1 2] [3 4]]? Or how about [1 2] and [[1 2] [[5 6]]]?
The first example works, and the result is [[2 3] [5 6]]. The second example,
on the other hand, does not work and instead produces a run-time error. 

The rule governing this behavior is as follows. The system starts by comparing
the shapes of the arguments. In the first case, the shapes are [2] and
[2 2]. The important think to notice is that [2] is a prefix of [2 2]. For the
second example, the shapes are [2] and [3 2]. In this case, neither shape is a
prefix of the other, so the system produces a run-time error.

After determining that the shapes are compatible, the shape of the output can be
determined. It is simply the shape of the argument with the longer shape. In order
to carry out the operation, Remora seemingly lifts the shorter argument by copying
it to match the shape of the longer one. This is best understood in terms of
indexing. Suppose the shorter argument has shape [10 5] and the larger one
has shape [10 5 3 4]. The shorter argument is lifted from rank-2 to rank-4, and the
way this is done is by returning the value in $A[i,j]$ when asked for the value
of $A[i,j,k,l]$. In other words, the shorter argument is replicated along the
extra dimensions.

There are many other complications, but one in particular must be addressed. The
semantics of Remora use Currying for function application. So the computation 
of \texttt{(+ 1 2)} is actually performed in multiple steps:
\begin{enumerate}
\item First, the arguments are grouped into a single list, so we really have
  something like \texttt{(+ (1 2))}.
\item Then, the function is applied to the first argument, resulting in a new
  anonymous function that I call \texttt{1+} in homage to ACL2. We now have
  \texttt{(1+ (2))}.
\item Next, the function \texttt{1+} is applied to the second argument, resulting
  in a new anonymous function that I call \texttt{3+}. We now have
  \texttt{(3+ ())}.
\item At this point, we are out of arguments, so the function returns the hidden
  argument in \texttt{3+}, which is to say \texttt{3} as expected.
\end{enumerate}

To give a better idea of what's going on, consider the example of adding the
vectors [1 2] and [3 4]. The steps proceed as follows:
\begin{enumerate}
\item \texttt{(+ ([1 2] [3 4]))}, treating the operation as a function working on a list of (Curried) arguments.
\item \texttt{([1+ 2+] ([3 4]))}, where the ``function'' is now a vector in its own right.
\item \texttt{([4+ 6+] ())}, where each function in the vector operates on it corresponding argument (and returns a function).
\item \texttt{[4 6]}, the final answer.
\end{enumerate}
You may have been surprised at the second step, where the function became an array
of functions. This is naturally permitted in Remora, as a higher-order language.
When a function isn't scalar, it is treated as an ordinary vector for the purpose
of function application. In this example, it was applied to an isomorphic vector
of arguments, but if it hadn't been, the same lifting rules mentioned above would
apply. It is interesting that the idea of function vectors is seemingly esoteric,
but it's actually used in all (data) vectors operations because of Currying.

All of these details and more are handled by the ACL2 implementation of Remora.
In the interest of full disclosure, I had no part in that implementation; I am
simply in awe of it. For my purpose, it serves as the ``gold standard'' for the 
semantics of Remora, and I use it to reason about my Remora programs. Technically,
the proofs are not about Remora programs, but rather about what the ACL2 implementation
of Remora does when it evaluates those programs. This is all good, but it comes
at a price. Even simple Remora programs require reasoning about the details of
the ``gold standard'' implementation, which has to deal with \textbf{all} of the
complications. This can be done, e.g., as in the PLT Redex 
project~\cite{felleisen2009semantics} or any number of complicated hardware models
in ACL2, but it is not easy.

For the remaining of the paper, it is useful to have a very rough idea of the 
ACL2 implementation of Remora. The relevant portion is a clique of mutually
recursive functions that interpret a Remora expression. The entry point is
\texttt{eval-expr}, which looks at an expression and dispatches execution to
a specialized member of the clique. For function applications, including
built-in functions, it calls the function \texttt{eval-app}, which manages
the entire process including the Currying loop described above. At each
iteration, \texttt{eval-loop} calls \texttt{eval-app-list}, which evaluates
a function vector on a vector of arguments. The result is a vector, which
is then repackaged by \texttt{eval-app} into the appropriate shape.

\section{The Simplified Semantics}
\label{sec:redex}

In this section, we describe the methodology we've developed to reason about
the behavior of the ACL2 Remora implementation. We focus on the lifting
semantics, because this is the more interesting aspect of the language (besides
the GPU compilation, which is the real prize.)

\begin{algorithm}
\caption{Function Application in the Interpreter}\label{alg:eval-app}
\begin{algorithmic}[1] % [1] enables line numbering
\Function{EvalApp}{$funval, argvals, limit$} \Comment{Evaluate a function on a list of arguments}
    \If{$limit \le 0$} \Comment{Check for recursion limit}
        \State \Return{error}
    \EndIf
    \If{$arglvals \text{ is empty}$} 
        \State \Return{funval}
    \EndIf
    \State $argval \gets \Call{Car}{argvals}$
    \State $paramdims \gets \Call{ParamShape}{funval}$ \Comment{Propagate failure as needed}
    \State $argdims \gets \Call{Shape}{argval}$ 
    \State $argframe \gets \Call{MergeParamShape}{paramdims, argdims}$ \Comment{Propagate failure as needed}
    \State $funframe \gets \Call{Shape}{funval}$ \Comment{Propagate failure as needed}
    \State $pframe \gets \Call{MergeShape}{funframe, argframe}$ \Comment{Propagate failure as needed}
    \State $funcells \gets \Call{GetCells}{funval, funframe, pframe}$ \Comment{Propagate failure as needed}
    \State $argcells \gets \Call{GetCells}{argval, argframe, pframe}$ \Comment{Propagate failure as needed}
    \State $resultcells \gets \Call{EvalAppList}{funcells, argcells, limit-1}$ \Comment{Propagate failure as needed}
    \State \Return{$\Call{EvalApp}{\NestedCall{MakeVector}{resultcells, pframe}, \NestedCall{Cdr}{argvals}, limit-1}$}
\EndFunction
\end{algorithmic}
\end{algorithm}

The bulk of the work was to create ACL2 functions that can reason about the
interpreter shown in Alg.~\ref{alg:eval-app}. As you can see, there is a
significant amount of error checking, which must be reasoned about carefully.
At first, I was expecting to capture what a good call to one the clique
functions was, i.e., how can the caller be sure that the arguments are within
the expected range. However, I soon realized that it was more effective to
take a page from partial correctness and reason about the function results
when the function returns without error. This still requires careful reasoning
about error propagation, such as the following rule:
\begin{lstlisting}
(defthm 
    propagate-not-reserrp-cells-at-depth-in-expr-value-list-when-vector
    (implies (and (equal (expr-value-kind val) :vector)
                  (expr-value-wfp val)
                  (not 
                   (reserrp (cells-at-depth-in-expr-value val depth)))
                  (equal depth (len (dims-of-expr-value val))))
             (not
              (reserrp
               (cells-at-depth-in-expr-value-list 
                (expr-value-vector->elems val)
                (+ -1 depth)))))
  :hints ...)
\end{lstlisting}
This rule guarantees that if \texttt{cells-at-depth-in-expr-value} did not
raise an error, neither can that same function with a specific different set
of arguments. Dealing with errors in a disciplined manner was one of the big
challenges of this project. (Mutual recursion was the other.)

To clarify our approach, consider the following lemma. This describes a single
roundtrip of the function \texttt{eval-app-list} in the case that it's called
with a simple binary operator, e.g., \texttt{plus}, and an arbitrary list of
arguments. Recall that it gets only a single vector argument, since Remora's
execution is Curried:
\begin{lstlisting}
(defthm eval-app-list-when-primop-binary-and-bases
  (implies (and (list-of-primop-int-binary funcells)
                (list-of-base-values argcells)
                (equal (len funcells) (len argcells))
                (not (reserrp (eval-app-list funcells argcells limit))))
           (equal (eval-app-list funcells argcells limit)
                  (pairwise-curry-binary-fn funcells argcells)))
  :hints ...)
\end{lstlisting}
Notice how we check for the validity of the result in the hypothesis, thus
providing something similar to partial correctness. The function
\texttt{pairwise-curry-binary-fn} is an ACL2 function that implements
addition over lists. It does not need to worry about arbitrary shapes, since
\texttt{eval-app} extracts all the cells from the arguments before making
the call to this function---and it recovers the shape of the result after the
call. It should be stated that this function is extremely simple because it
explicitly expects the function to be a binary operator, which is always treated
as a scalar, i.e., rank-0 function. The result may be a vector of Curried
functions, but the function \texttt{funval} is always a scalar here. That
greatly simplifies the shape reasoning, e.g., the result shape is always
exactly the same as the argument shape, and all arguments have compatible
shapes at this point.

The situation is a little more complicated for the call to \texttt{eval-app}.
For this particular case, where the function is a binary operator and not a
vector of functions, the situation is not too bad. The following theorem
describes a single run through the function \texttt{eval-app}:
\begin{lstlisting}
(defthm eval-app-when-funval-is-binary-op
  (implies (and (equal fun-frame (dims-of-expr-value funval))
                (expr-valuep funval)
                (expr-value-case funval :primop)
                (primop-value-case (expr-value-primop->val funval)
                                   :int-binary)
                (equal argval (car argvals))
                (expr-value-wfp argval)
                (expr-valuep argval)
                (expr-is-nested-vectors-of-base-values argval)
                (equal arg-frame (dims-of-expr-value argval))
                (equal pframe arg-frame)
                (equal funcells (lift-expr-value-to-frame 
                                  funval fun-frame pframe))
                (equal argcells (lift-expr-value-to-frame
                                  argval arg-frame pframe))
                (not (reserrp (eval-app funval argvals limit))))
            (equal (eval-app funval argvals limit)
                   (eval-app (expr-value-with-nonempty-dims
                              pframe
                              (pairwise-curry-binary-fn funcells  
                                                        argcells))
                             (cdr argvals)
                             (1- limit))))
  :hints ...)
\end{lstlisting}

Similar functions describe the behavior of \texttt{eval-app} and \texttt{eval-app-list} 
when the function being executed is a Curried function vector, which as mentioned
previously is extremely common in Remora. The theorems are similar but more
complex.

The more important point is that these theorems can be daisy-chained to reason
about an entire function call. Doing that lets us reason about what the ``plus''
function does, while completely ignoring the details of the interpreter.
E.g., Currying is handled by the interpreter behind the curtain, but we can
still live in a world where the semantics is just $beta$-reduction. That requires
some care in connecting the output of one call to \texttt{eval-app} to the
next. One immediate complication is that \texttt{eval-app} works by splitting
its argument into a linear list of cell values, then it combines the resulting
list of values into a Remora (possibly multidimensional) vector. The next call
to \texttt{eval-app} is expecting a Remora vector, so we have to ensure that
the taking apart and putting back together works as expected. We did this in
the following lemma:
\begin{lstlisting}
(defthm undo-expr-value-with-nonempty-dims-3
  (implies (and (expr-value-listp cells)
                (expr-value-list-wfp cells)
                (pos-listp frame)
                (equal (len cells)
                       (nat-list-product frame))
                (prefixp frame pframe)
                (not (reserrp
                      (cells-at-depth-in-expr-value
                        (expr-value-with-nonempty-dims frame cells)
                        (len frame)))))
           (equal (lift-expr-value-to-frame
                   (expr-value-with-nonempty-dims frame cells)
                     frame
                     pframe)
                  (repeat-each (nat-list-product
                               (nthcdr (len frame) pframe))
                               cells)
                  ))
  :hints ...)
\end{lstlisting}
Notice the conclusion of the theorem. The function 
\texttt{expr-value-with-nonempty-dims} is the last thing that
the inner \texttt{eval-app} does, in order to package the result cells into
a Remora vector. Then the function \texttt{lift-expr-value-to-frame} is the first
thing that the outer call to \texttt{eval-app} does, when it takes the
input arguments and extracts all its cells. The result of putting back
and taking apart again is a call to \texttt{repeat-each}, which in
this context takes the result cells and replicates them along the extra
dimensions as necessary. The point is that the actual result of all this
is the \texttt{cells} variable, which was created in the inner iteration
and passed unchanged to the outer one. There are other similar ``glue'' 
lemmas that are needed, but this is the most interesting one. These theorems
can now be grouped together to reason about the entire function application,
resulting in a very simple $\beta$-reduction semantics. We acknowledge that
this means our approach simply does not work for programs that deliberately
use Currying, but we think the tradeoff is well worth it, especially after
spending a lot of time doing it the hard way!

All of this leads to the following theorem, which completely characterizes the
behavior of \texttt{eval-app} when the function is a binary operator and the
arguments are a pair of compatible vectors. The proof proceeds by unfolding the
evaluation of \texttt{eval-app} and \texttt{eval-app-list} using the theorems
above, and then using the ``glue'' lemmas to connect the output of one iteration
to the next. The final piece is to simplify the resulting expression that uses
\texttt{pairwise-curry-binary-fn} and \texttt{pairwise-curry-binary-x-fn} to
carry the Curried arguments into an equivalent expression that performs the
binary operation on the two lists at once. This particular simplification is done
purely by reasoning about lists in ACL2, and does not require any knowledge of 
the Remora semantics or the ACL2 interpreter. Note that this final result has the
shape of a commutative diagram. It equates the behavior of \texttt{eval-app} by
first converting the two arguments into ACL2 lists (using \texttt{get-cells-from-expr-value}), 
then performing the binary operation using an ACL2 function (\texttt{pairwise-binary-args-fn}), 
and finally converting the result back into a Remora vector (using \texttt{expr-value-with-nonempty-dims}).
The final result is below:

\begin{lstlisting}
(defthm eval-app-when-funval-is-binary-op-fully
    (implies (and (expr-valuep funval)
                  (expr-value-case funval :primop)
                  (primop-value-case (expr-value-primop->val funval)
                                     :int-binary)
                  (expr-value-wfp arg1)
                  (expr-valuep arg1)
                  (expr-value-wfp arg2)
                  (expr-valuep arg2l)
                  (expr-is-nested-vectors-of-base-values arg1)
                  (expr-is-nested-vectors-of-base-values arg2)
                  (equal arg1-frame (dims-of-expr-value arg1))
                  (equal arg2-frame (dims-of-expr-value arg2))
                  (equal (list-prefix-join (list arg1-frame arg2-frame))
                         (mv t pframe))
                  (not 
                   (reserrp (eval-app funval (list arg1 arg2) limit)))
                  )
             (equal (eval-app funval (list arg1 arg2) limit)
                    (expr-value-with-nonempty-dims
                     pframe
                     (pairwise-binary-args-fn
                      (repeat-each (nat-list-product pframe)
                                    (get-cells-from-expr-value funval))
                      (repeat-each (nat-list-product
                                    (nthcdr (len arg1-frame) pframe))
                                   (get-cells-from-expr-value arg1))
                      (repeat-each (nat-list-product
                                    (nthcdr (len arg2-frame) pframe))
                                   (get-cells-from-expr-value arg2))))))
    :hints ...)
\end{lstlisting}

The fact that the results of the operation from one iteration to the next
is kept in a simple list turns out to be quite convenient. Think, for example,
of a commutative operator, like addition. The theorem above tells us that the
entire process of adding two vectors is equivalent to a simple map operation
that does addition over two lists. This ``map'' operation is very common in
ACL2, and we're very good at reasoning about them. So it was straightforward
to show that commutativity of addition lifts to the vector case. Using the
theorems above, we now have a theorem about the commutativity of addition
\texttt{in Remora}. 

\section{Equivalent Expressions in ACL2}
\label{sec:acl2-remora}

While the previous sections described the work we've done for
the past year, this section describes work that we're wrapping up right now.
Our original plan was that we could define the semantics of Remora programs
by providing an equivalent ACL2 function. We abandoned that approach because
it doesn't appear feasible, but after doing the work described in the previous
sections, we changed our mind and started experimenting.

The key idea is related to the ``glue'' theorems described above. But in this
case, the round trip is to an ACL2 list of lists, as opposed to a single flat
list. The ACL2 lists hold ACL2
objects instead of the Remora cells, so functions on those data structures are
POAL, as in Plain Old ACL2 Lists.

We have a pair of encoder/decoder functions that convert from Remora vectors
to ACL2 nested lists. We also have a flattener that takes a nested list and
turns into a linear list of cells and back. What's missing is the connection
between that linear list and the one used between steps in the $\beta$-reduction.
That will establish the commutative diagram that shows you can execute the
Remora program or convert the arguments to ACL2 lists, run the equivalent ACL2
program on lists, then convert the result back to Remora---and end up with the
same answer as the original Remora program. Another way to look at this is to
use the ACL2 program as a specification for the Remora program, and end up with
a proof that the Remora program meets that specification, but obviously much
faster.

The most interesting part of the project is the function 
\texttt{nested-map} that takes as arguments a ``function'' and its arguments.
Right now, the function argument is an ACL2 identifier that is used to look
up one of the built-in functions in a table. After all, ACL2 is not higher-order.
But the other arguments can be arbitrary nested lists, as long as they are
compatible. The result is a new rested list of the appropriate shape. The ongoing
work is to prove this function returns the same shape that the Remora semantics
expects.

To be clear, this will not work for all Remora programs, but it will work with
many of the existing examples. In particular, we're hoping it will enable us to
formalize the Darknet example.

\section{Conclusion}
\label{sec:conclusion} 
 
Novel programming languages come and go, but the Remora language is especially
interesting, because of its significant potential for GPU programming. As the
Darknet example shows, they are focused on AI applications, more so than on
traditional scientific computing---though it could obviously be used for that
as well.

We have been working on building a methodology to reason about the correctness
of Remora programs, without sacrificing the relative ease of reasoning about
pure Lisp functions. In the future, we plan to cover more and more of the
language semantics. Particularly lacking right now is any thought of supporting
user-defined functions, so that is our next step. That will present a challenge,
because the Remora semantics allows a function to specify the shape of its
input arguments. The current code expects function to work only on scalars, so
that is a significant simplification.

After that, we hope to work on formalizing significant Remora examples, like the
Darknet showcase.

\nocite{*}
\bibliographystyle{eptcs}
\bibliography{remora-lifting}

\end{document}